\documentclass[sigconf,9pt,screen,nonacm]{acmart}
\renewcommand\footnotetextcopyrightpermission[1]{}
\AtBeginDocument{%
  }

\setcopyright{none}

\usepackage{enumitem}
\usepackage{listings}
\usepackage{tabularx}

\definecolor{codekeyword}{RGB}{0,90,158}
\definecolor{codefunc}{RGB}{111,66,193}
\definecolor{codecomment}{RGB}{110,118,129}
\definecolor{codestring}{RGB}{163,21,21}

\lstdefinestyle{kernelcode}{
  language=C,
  basicstyle=\ttfamily\scriptsize,
  keywordstyle=\color{codekeyword}\bfseries,
  keywordstyle=[2]\color{codefunc},
  morekeywords=[2]{__inet_lookup_skb,indirect_call_gro_receive,inet_gro_receive,
    ip_fast_csum,ip_is_fragment,nft_payload_eval,nft_thoff,page_to_skb,
    pskb_may_pull,rcu_dereference,skb_add_rx_frag,skb_copy_bits,
    skb_gro_flush_final,skb_gro_header_fast,skb_gro_offset,skb_gro_pull,
    skb_network_offset,skb_put_data,skb_set_transport_header,skb_tailroom,
    tcp_v4_rcv,unlikely},
  commentstyle=\color{codecomment}\itshape,
  stringstyle=\color{codestring},
  numbers=left,
  numberstyle=\scriptsize,
  numbersep=8pt,
  stepnumber=1,
  xleftmargin=2.2em,
  framexleftmargin=1.6em,
  breaklines=true,
  columns=fullflexible,
  keepspaces=true,
  showstringspaces=false,
  escapeinside={(*@}{@*)},
  captionpos=b,
  aboveskip=0.6em,
  belowskip=0.6em,
}

\usepackage[most]{tcolorbox}
\newtcolorbox{mybox}{
  colback=blue!5!white,    %
  colframe=blue!50!white,  %
  arc=4mm,                 %
  boxrule=0.5pt,           %
  left=10pt, right=10pt,   %
  top=3pt, bottom=3pt,   %
}
\usepackage{caption}
\newcommand{\vsocknet}{Vsock-net}
\newcommand{\secref}[1]{\hyperref[#1]{\S~\ref*{#1}}}
\AtBeginDocument{%
}

\begin{document}

\pagestyle{plain}

\title{Vsock-net: Safe and Fast Paravirtualized Network I/O for Confidential VMs}

\author{Yun-Tang Chang}
\affiliation{\institution{National Taiwan University}\city{Taipei}\country{Taiwan}}
\email{r15922071@ntu.edu.tw}
\author{Hao-Jung Wei}
\affiliation{\institution{National Taiwan University}\city{Taipei}\country{Taiwan}}
\email{r12922072@csie.ntu.edu.tw}
\author{Shih-Wei Li}
\affiliation{\institution{National Taiwan University}\city{Taipei}\country{Taiwan}}
\email{shihwei@csie.ntu.edu.tw}
\renewcommand{\shortauthors}{Chang et al.}

\begin{abstract}

Confidential Virtual Machines (CVMs) are increasingly deployed to secure proprietary workloads and data in multi-tenant cloud environments. However, the Trusted Computing Base (TCB) of CVMs includes a complex and potentially buggy kernel network stack, in which any vulnerability can compromise their security guarantees. We present \vsocknet{}, a paravirtualized network delegation architecture for Linux-based CVMs that leverages the virtio-vsock device to transparently proxy guest network traffic to the host, completely eliminating the TCP/IP stack from the guest TCB. \vsocknet{} optimizes the network data path to reduce the performance overhead typically associated with network delegation, while enhancing virtio-vsock to meet the demands of cloud workloads. The evaluation of our Linux \vsocknet{} prototype on KVM demonstrates that it significantly outperforms state-of-the-art virtio-vsock-based network delegation. Furthermore, we show that reducing TCB for security does not compromise efficiency: \vsocknet{} can outperform de facto virtio-net configurations that rely on a full in-guest Linux TCP/IP stack. In addition, our virtio-vsock optimizations substantially improve performance over mainline virtio-vsock, which can benefit other systems built on virtio-vsock.

\end{abstract}


\renewcommand\footnotetextcopyrightpermission[1]{}
\settopmatter{printfolios=true}

\maketitle

\section{Introduction}

Confidential computing has emerged to secure sensitive user workloads hosted on public, multi-tenant, and shared cloud VM environments. Hardware vendors have introduced architectural extensions to support Confidential Virtual Machines (CVMs), whose CPU and memory states are protected from privileged software, such as the hypervisor and its host OS.

Modern CVMs have a large Trusted Computing Base (TCB). Specifically, the standard deployment model includes a monolithic OS kernel, like Linux, within the CVM's trust boundary, and any vulnerability in its millions of lines of code could nullify the CVM's security guarantees~\cite{lefeuvre22hotos}. The network stack is a primary concern, because its vulnerabilities can be exploited from both sides of the CVM boundary. The host or a remote attacker can send crafted packets to execute code in the guest kernel~\cite{cve202698432,cve201610229}. The host can also modify packets in the memory that it shares with the guest while the guest processes them: our analysis of Bifrost~\cite{bifrost23atc}, a network I/O framework for CVMs that guards against such tampering, finds a Time-of-Check-to-Time-of-Use (TOCTTOU) bug that lets the host bypass the guest's firewall rules (\autoref{sec:motivating:example}). An unprivileged application inside the CVM that an attacker has already compromised can invoke the network stack through system calls to escalate privileges~\cite{cve202227666} or read kernel memory~\cite{cve20137263}. Recent studies~\cite{netpanic26sp,tcpfuzz-atc-21} continue to uncover vulnerabilities in the Linux network stack. We argue that the network stack should be removed from the CVM rather than secured in place, because a codebase of this size cannot be audited thoroughly against all of these risks.

Network delegation forwards socket operations out of a virtualized environment to the host. It originated as a performance optimization for VMs and containers that trust the host~\cite{hidekisac09,254414,227669}, and recent work~\cite{splitcont2025usenix,graminetdx24ccs,libkrun} revives it to remove the network stack from the TCB of CVMs, reducing their attack surface. Split containers~\cite{splitcont2025usenix} forward guest system calls over a custom transport, whereas Gramine-TDX~\cite{graminetdx24ccs} and libkrun~\cite{libkrun} build on the paravirtualized virtio-vsock~\cite{virtio-vsock} device, which KVM already supports upstream, streamlining adoption. Gramine-TDX targets a custom library OS, while libkrun's Transparent Socket Impersonation (TSI) extends guest Linux to achieve seamless network delegation.

However, existing virtio-vsock-based network delegation architectures~\cite{graminetdx24ccs,libkrun} incur substantial performance overhead, which limits their practical viability in cloud platforms. First, they forward traffic to the host network stack through userspace relays, whose system calls, context switches, and data copies degrade performance. Second, bounce buffering adds a payload copy between private guest memory and the shared bounce buffer on every transfer. Third, virtio-vsock was designed for low-bandwidth communication: unlike virtio-net, it lacks segmentation offloading~\cite{segmentation-offloads}, and the virtio-vsock device in KVM exposes a single RX/TX virtqueue pair, which prevents workloads from scaling across CPU cores.

This paper presents \vsocknet{}, a paravirtualized network delegation architecture for Linux-based CVMs. \vsocknet{} addresses the security risks of including a complex, potentially buggy kernel network stack by removing it from the CVM's TCB. Like libkrun, \vsocknet{} delegates networking from a Linux guest over virtio-vsock at the socket layer. To support unmodified applications, it backs each TCP socket that an application requests with a guest vsock socket and forwards the payloads through virtio-vsock to the host, which passes them to its network stack. %

Unlike Gramine-TDX~\cite{graminetdx24ccs} and libkrun~\cite{libkrun}, \vsocknet{} keeps the data path in the host kernel. \vsocknet{} incorporates vhost-vsock, a virtio-vsock backend that provides the data plane in the host Linux kernel space. This enables sockmap~\cite{sockmap23}, a Linux eBPF-based kernel mechanism, to efficiently redirect traffic between the TCP and vsock sockets associated with CVMs directly in the host kernel, eliminating the userspace relay overhead required in these architectures and reducing memory-copying latency and context-switching costs. In addition, \vsocknet{} incorporates a zero-copy mechanism that eliminates the extra payload copy that bounce buffering adds along the virtio-vsock data path.

We improve the virtio-vsock device itself to meet the high network throughput and low-latency requirements of cloud workloads. First, we add receive offloading~\cite{segmentation-offloads}: the virtio-vsock backend supports Generic Receive Offload (GRO), coalescing packets to optimize CPU usage and virtqueue capacity. Second, we extend the device abstraction to expose multiple RX/TX virtqueue pairs to scale high-throughput workloads. Finally, we optimize the current virtio-vsock front-end driver to reduce resource contention during virtqueue management and to reduce synchronization overhead.

We implemented a prototype of \vsocknet{} by extending the Linux kernel and QEMU for AMD SEV-SNP, and evaluated it with unmodified commodity applications such as Nginx and Redis. \vsocknet{} significantly outperforms libkrun, improving RX throughput by $20.07\times$ while reducing round-trip latency by $22.62\%$. These gains carry over to real applications, where \vsocknet{} outperforms libkrun by more than $3\times$ in Nginx. %
\vsocknet{} even outperforms the de facto virtio-net baseline that runs a full in-guest TCP/IP stack, achieving $45.03\%$ and $14.40\%$ higher RX and TX throughput, respectively. In application benchmarks, \vsocknet{} achieves up to $25.71\%$ higher Memcached throughput than virtio-net. Finally, in standalone virtio-vsock microbenchmarks, our optimized virtio-vsock delivers up to $2.47\times$ the throughput of mainline virtio-vsock, showing that our optimizations make virtio-vsock viable as a high-throughput data-path transport. %

We summarize the key contributions of our paper:
\begin{itemize}[leftmargin=*]
    \item We identify a TOCTTOU vulnerability in Bifrost~\cite{bifrost23atc}, of the class that Bifrost is designed to eliminate (\autoref{sec:motivating:example}). It shows that securing a network stack as large as Linux's is error-prone.
    \item We present \vsocknet{}, a paravirtualized network delegation architecture for Linux-based CVMs. It removes the TCP/IP stack from the guest, leaving a networking TCB more than $10\times$ smaller and making \vsocknet{} immune to this attack.
    \item We identify the bottlenecks along the delegation path—userspace relaying, bounce-buffer copies, and the limitations of the virtio-vsock device—and resolve them. \vsocknet{} outperforms libkrun~\cite{libkrun}, a state-of-the-art network delegation architecture, and even virtio-net, which shows that a smaller TCB need not cost performance.
    \item We show that our virtio-vsock optimizations alone substantially raise throughput over mainline virtio-vsock, which can benefit other systems built on virtio-vsock, such as Kata Containers~\cite{8939164} and AWS Nitro Enclaves~\cite{nitro-enclaves}.
\end{itemize}

\section{Background and Motivating Example}
\label{sec:background}

\subsection{Virtio and vsock}
\label{sec:bg:vsock}
Virtio devices are prevalent in cloud virtual machines due to their efficiency and ease of use. They support multiple paravirtualized device types, including network, block, and graphics. %
A virtio device associates a front-end driver within the guest kernel and a host-side backend; the latter builds on the host OS's functionality, such as device drivers, to implement the virtio device's control and data planes. The front-end driver configures the device's control plane to set protocol features and the addresses and sizes of the virtqueues used for I/O request submission. A virtio device consists of a pair of shared-memory virtqueues, one for the TX path and one for the RX path. Each virtqueue includes two ring buffers, the available ring and the used ring, and a descriptor table. 

To submit a request, such as committing a send or receive buffer, the front-end driver posts one or more descriptors, each referencing guest memory buffers, to the available ring of the virtqueue. To process guest requests, the backend consumes descriptors from the virtqueue to acquire memory buffers. When completing processing, the virtio backend posts descriptors to the used ring and may also issue a virtual interrupt to notify the guest. Upon notification, the guest front-end driver fetches from the used ring for further processing. A virtio device usually associates a worker thread with both the front-end and the backend to support asynchronous processing and provides a lock to protect access to the shared virtqueue data structures. 

\textbf{Virtio-vsock}~\cite{virtio-vsock} builds on the virtio protocol to provide a socket-based communication channel for guest VMs and their host. Applications interact with vsock through a POSIX-style socket interface. Instead of IP addresses, virtio-vsock uses socket addresses formed from a 32-bit context identifier (CID) and a 32-bit port number. The CID identifies a VM or the host, and the port identifies a service on that machine. The virtio-vsock front-end driver in the guest and a corresponding backend on the host implement the underlying transport. Cloud platforms adopt virtio-vsock, including Kata Containers~\cite{8939164} and AWS Nitro Enclaves~\cite{nitro-enclaves}, for VM management and service communication. Because the intended use case does not require high performance, virtio-vsock is kept simple, with fewer than 5K lines of code (LoC)—an order of magnitude fewer than Linux's TCP/IP stack.

\subsection{Confidential VMs (CVMs)}
\label{sec:cvms}

Major hardware vendors have introduced architectural extensions for CVMs, including AMD SEV-SNP~\cite{sevsnp20}, Intel TDX~\cite{tdx}, and Arm CCA~\cite{cca}. These architectures protect the confidentiality and integrity of a CVM's data in use—namely its CPU register state and memory—so that a malicious host can neither read nor tamper with it. They do not protect the data that a CVM exchanges through I/O; instead, they expect the CVM to protect its I/O payloads with end-to-end encryption, such as TLS~\cite{rfc8446}.

Because the host cannot access a CVM's private memory, paravirtualized I/O, which exchanges data through memory shared between the guest and the host, relies on bounce buffers. In Linux, the Software I/O Translation Buffer (SWIOTLB)~\cite{linux-swiotlb,li2019sev-io} subsystem manages these buffers. On the TX path, the guest copies network headers and payloads from private memory into a shared bounce buffer; on the RX path, it copies the data that the host placed in the buffer back into private memory. Prior work~\cite{bifrost23atc,damn18asplos} shows that this extra copying significantly degrades network performance.

\subsection{Socket Forwarding: socat and eBPF sockmap}
\label{sec:bg:forwarding}

In Linux-based systems, forwarding mechanisms relay network packets, interconnecting multiple network interfaces—virtual or physical—into a single, unified logical network segment. Two commonly used methods are the userspace relay mechanism and in-kernel traffic redirection.

\textit{socat}~\cite{socat} is a userspace application on Linux that provides network payload forwarding between two independent data channels. A parent process listens for incoming TCP connections and forks one child process per connection. %
Each child process then enters a bidirectional transfer loop and subsequently polls to monitor socket operations; if the socket is ready, it issues the \texttt{read()} and \texttt{write()} system calls to copy data from one socket into a userspace buffer and relay the data to the peer socket. This forwarding path crosses the user–kernel boundary and introduces extra copies between kernel and userspace buffers, incurring non-trivial performance overhead. Also, the fork-per-connection model stresses host memory usage and scheduling overhead.

Alternatively, the Linux eBPF \textit{sockmap}~\cite{sockmap23} framework provides an in-kernel socket redirection facility. It pairs an eBPF map~\cite{bpf-maps} storing socket associations with an eBPF-based verdict program. This program triggers on data arrival to dynamically select the target peer socket for redirection. Notably, sockmap does not execute socket-to-socket forwarding synchronously. Instead, it defers forwarding operations via the Linux workqueue subsystem~\cite{workqueue}, where dedicated worker threads process them asynchronously. This asynchronous execution decouples the reception path from the forwarding path but can incur scheduling latency.

\subsection{Network Delegation}
\label{sec:sock-delegate}

Existing network delegation architectures consist of (1) an interception layer that captures socket operations before they reach the kernel network stack, (2) a transport that carries them out of the isolated environment, and (3) a relay that executes them on a real host network stack. This recurring idea first appeared as a performance optimization for unprotected VMs~\cite{hidekisac09,vcanal,254414} and containers~\cite{227669,10143220,nakamuraacns18}. For VMs, socket-outsourcing~\cite{hidekisac09} and vCanal~\cite{vcanal} forward socket system calls to the host, and NetKernel~\cite{254414} moves the network stack from the guest into a separate VM, also simplifying management. For containers, Slim~\cite{227669}, SlimFast~\cite{10143220}, and socket-grafting~\cite{nakamuraacns18} let applications run directly on host sockets, avoiding a second stack traversal. These systems rely on a trusted host, making them incompatible with CVMs. 
Recent work~\cite{splitcont2025usenix,graminetdx24ccs,libkrun} revives network delegation to eliminate the network stack from the guest TCB in CVMs. Split containers~\cite{splitcont2025usenix} introduce a shadow-CVM design that, like legacy systems, requires a custom guest transport and hypervisor modifications to forward guest system calls. In contrast, Gramine-TDX~\cite{graminetdx24ccs} and libkrun~\cite{libkrun} leverage virtio-vsock—a standard paravirtualized guest-host communication device—offering three key advantages that simplify maintenance and development efforts. First, virtio-vsock exposes a standard socket interface, allowing socket system calls to be transparently remapped. Second, guest kernels such as Linux ship upstream virtio-vsock drivers; no custom transport layer is required, facilitating deployability and keeping the guest attack surface minimal. Finally, because mainstream hypervisors like KVM already support virtio-vsock, host-side relaying can be built on this existing abstraction to forward traffic to the host network stack.

However, existing virtio-vsock-based delegation architectures suffer significant performance overhead: they relay guest traffic to the host through a userspace component, and the virtio-vsock infrastructure that they build on neither supports zero-copy nor uses more than a single RX/TX virtqueue pair. We analyze these bottlenecks in \autoref{sec:design:opt}.

\subsection{Motivating Example}
\label{sec:motivating:example}

Bifrost~\cite{bifrost23atc} optimizes virtio-net for Linux-based CVMs that use in-kernel TLS (kTLS)~\cite{kernel-tls} for end-to-end encryption. kTLS normally writes its encryption and decryption results to a staging buffer, which costs a payload copy in addition to bounce buffering; Bifrost removes this copy by letting kTLS operate directly on bounce-buffer memory. This optimization applies only to encrypted payloads; plaintext data, such as protocol headers, must still be handled by bounce buffering. Because the bounce buffer is shared, a malicious host can modify these headers while the guest processes them and mount a TOCTTOU attack: if the guest reads a header more than once, it may act on a value that it never validated. To prevent such attacks, Bifrost enforces a One-Time Trusted Read (OTTR) discipline. On the RX path, the guest copies each packet header from the shared bounce buffer into private memory exactly once, before any reference to it, and never reads the shared copy again.

\begin{figure*}[tb]
    \centering
    \includegraphics[width=0.75\textwidth]{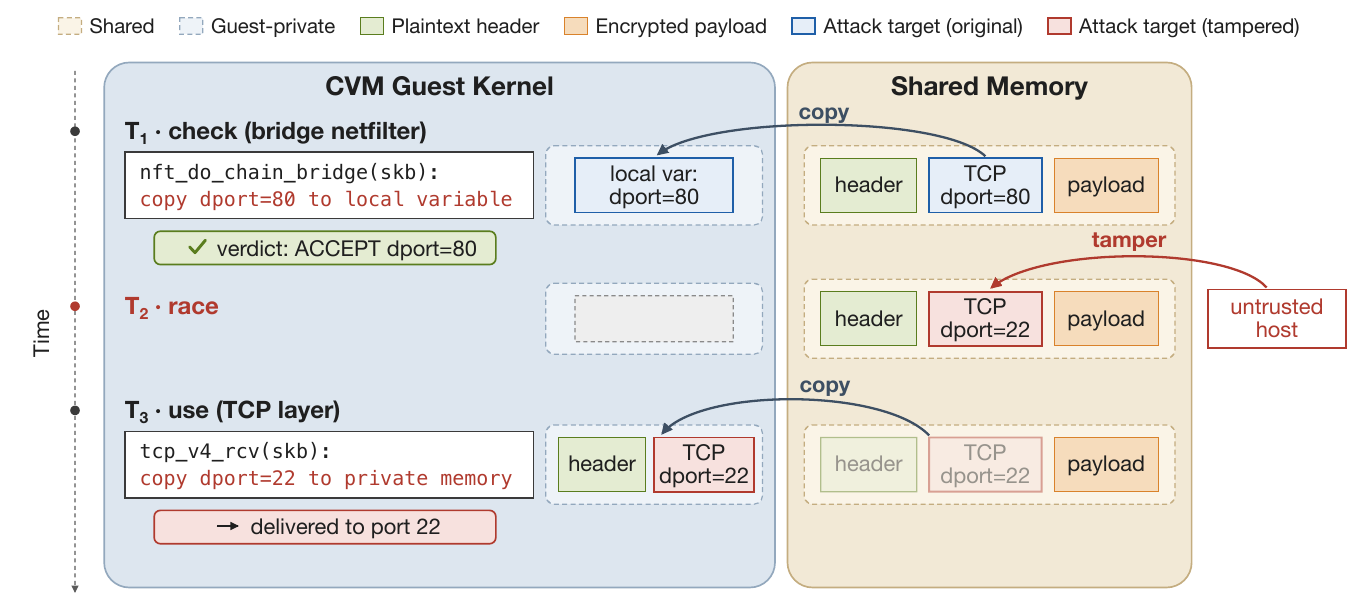}
    \caption{TOCTTOU on a shared TCP header. The bridge netfilter samples \texttt{dport}=80 into a local variable at $T_1$. The malicious host then rewrites the shared header to \texttt{dport}=22 at $T_2$. At $T_3$, the TCP layer copies the modified header into private memory and delivers the packet to sshd on port~22, bypassing the netfilter rule.}
    \label{fig:bridge-tocttou}
\end{figure*}

On the RX path of the Linux network stack, a protocol layer may validate a packet header either in the shared bounce buffer or in a copy held in private memory, and a header can stay in the bounce buffer until a later layer pulls it into private memory. In a CVM, this flexibility exposes a TOCTTOU attack surface: a malicious host can modify the bounce buffer in the interim so that the bytes the guest kernel validates differ from the bytes it later copies into private memory and acts on. Enforcing OTTR requires auditing every header access across the kernel network stack to find and eliminate such double reads.

\noindent \textbf{OTTR violation.}
We identified an OTTR violation in Bifrost's artifact~\cite{bifrost-artifact}. To illustrate it, we consider a scenario in which the CVM uses a standard Linux bridge to multiplex external network traffic; this setup is commonly used for containerized workloads. %

We assume that a container in the CVM exposes a public HTTP service on TCP port~80, while blocking external access to TCP port~22. To enforce this policy, the tenant installs an nftables~\cite{nftables-manpage} rule on the bridge forwarding path through the kernel's netfilter framework, so the rule is then evaluated whenever the bridge forwards an Ethernet frame from the external network to the container.
Thus, when an attacker initiates a TCP connection to port~22, the kernel drops the connection request before it reaches the container, preventing the connection from being established.

Consider a malicious host attempting to bypass the container netfilter rule and connect to an sshd listener on port~22 (\autoref{fig:bridge-tocttou}). The attacker first sends a SYN packet with the destination port set to ~80. Subsequently, the guest Linux's netfilter hook is invoked to enforce the configured policy; here, suppose the attacker manipulates the packet header such that the guest Linux defers copying headers from the shared bounce buffer into a private buffer (i.e., \texttt{skb->data}) until later protocol layers. This also forces the hook function to retrieve the port number directly from the header stored in the shared bounce buffer. In this example, since a connection on port 80 is permitted, the kernel continues forwarding the packet to the upper network layer.

Now, suppose that before the TCP layer processes the packet, the attacker rewrites the destination port field in the shared TCP header from ~80 to ~22 and updates the recalculated TCP checksum. %
When the TCP layer executes, the guest Linux pulls the TCP header from the shared bounce buffer into the private \texttt{skb->data} and accesses data from the buffer; this causes an OTTR violation—the header is read from the shared bounce buffer twice. In the example, without any checks, the guest kernel resolves port 22 from this private copy and approves the connection.
This TOCTTOU attack, carried out from the host, bypasses the netfilter rule that the guest kernel is intended to enforce and exposes connections to services that the tenant forbids external access to. %
This attack motivates \vsocknet{}: by removing the TCP/IP stack from the guest, it confines OTTR enforcement to the much smaller virtio-vsock codebase.

\section{Design}
\label{sec:design}

\subsection{Threat Model and Assumptions}
\label{sec:design:threat}

\vsocknet{} adopts the threat model of commodity CVM platforms such as AMD SEV-SNP. We trust the processor and the firmware that enforce CVM isolation. Within the guest kernel, we assume that the components \vsocknet{} relies on, namely the vsock socket layer and the virtio-vsock front-end driver, are implemented correctly. We assume that the rest of the guest software, including guest applications and kernel components outside \vsocknet{}, may contain exploitable vulnerabilities.

We consider two classes of attackers. External attackers control the data that reaches the CVM. They include remote attackers with network access to the CVM and a malicious host, a strong adversary who controls the hypervisor and all host software and thereby the hardware and I/O devices. Internal attackers run unprivileged code inside the CVM, either as untrusted workloads or after compromising a guest application. We assume that guest users do not voluntarily expose sensitive data to the host. As in prior work~\cite{graminetdx24ccs,bifrost23atc}, we assume that CVMs protect their network payloads with a correctly implemented end-to-end encryption protocol such as TLS, with proper key management and peer authentication, so that the host cannot carry out man-in-the-middle attacks.

\noindent\textbf{Security Goal.} \vsocknet{} aims to provide the same security guarantees as existing paravirtualized networking for CVMs, such as virtio-net, while removing the TCP/IP stack from the CVM's attack surface. 

\noindent\textbf{Out of Scope.} \vsocknet{} does not aim to match the isolation of device passthrough, in which the host has no access to the device assigned to the CVM. Like other paravirtualized I/O solutions, \vsocknet{} relies on host components to operate the network hardware. Because the host carries all traffic, it can drop, delay, reorder, inject, or misdirect packets and fabricate congestion signals; as in other CVM systems, we do not guarantee availability or performance against such an attacker. The host can also learn connection metadata from unencrypted headers~\cite{rfc9065}, such as addresses, ports, packet sizes, and timing, and, with network delegation, the TCP state that it maintains on behalf of the guest, such as socket options, the congestion control algorithm, and window sizes. This information~\cite{lefeuvre22hotos} forms a side channel that reveals guest behavior, which we consider out of scope. We also exclude hardware side-channel~\cite{Wilke_Wichelmann_Rabich_Eisenbarth_2023,reloadreload25asplos} and physical attacks from our threat model. Internal attackers can still exploit vulnerabilities in guest applications and in kernel components other than the network stack; defending against these attacks is orthogonal to our work.

\subsection{Overview}

We present \vsocknet{}, a paravirtualized network delegation architecture for Linux-based CVMs. \vsocknet{} uses the virtio-vsock device as the transport between the guest and the host: it forwards the payloads of guest TCP sockets over virtio-vsock to the host, which passes them to its own network stack. The TCP/IP stack is therefore excluded from the guest kernel, which retains only the vsock socket layer and the virtio-vsock front-end driver. Together, these components comprise approximately 5K lines of code, including the modifications made in this work. In comparison, the IPv4 implementation of the TCP/IP stack alone comprises more than 80K lines of code. Excluding the TCP/IP stack from the guest kernel removes vulnerabilities in that stack from the CVM's attack surface. In addition to providing this security benefit, \vsocknet{} addresses performance limitations from prior virtio-vsock-based delegation, Gramine-TDX~\cite{graminetdx24ccs} and libkrun~\cite{libkrun} (\autoref{sec:design:opt}), enhancing security without degrading network performance.

\vsocknet{} exchanges data with the untrusted host using virtio's bounce-buffering mechanism, which virtio-vsock already employs. Unlike prior approaches~\cite{splitcont2025usenix,254414,227669,10143220}, \vsocknet{} does not require a custom data-transfer mechanism, thereby reducing development and maintenance effort. CVMs encrypt payloads with end-to-end encryption when transferred through the bounce buffer. For unencrypted virtio-vsock headers, \vsocknet{} enforces OTTR by ensuring that the guest Linux copies each header from the shared bounce buffer into private memory exactly once. All subsequent accesses to the header use the private copy. This design prevents the aforementioned TOCTTOU attack by removing the network stack code that violates OTTR from CVMs, while the codebase required for \vsocknet{} is sufficiently small to permit a full audit.

\vsocknet{} transparently hooks at the socket layer to proxy network traffic from the guest directly to the virtio-vsock backend and then to the host network stack.
\vsocknet{} exposes the standard POSIX socket interface~\cite{tcp-manpage} and requires no modifications to guest applications, thereby preserving application portability. It extends the Linux socket layer to substitute the virtio-vsock transport for the TCP implementation underlying guest application socket descriptors. When a guest application requests a TCP socket (e.g., \texttt{AF\_INET} with \texttt{SOCK\_STREAM}), \vsocknet{} intercepts the request in the guest kernel, creates a vsock socket, %
and returns a descriptor backed by the resulting guest vsock socket. Subsequent operations, including \texttt{bind()}, \texttt{listen()}, \texttt{accept()}, \texttt{connect()}, and data transfers, execute directly on the guest vsock socket. This substitution preserves the port numbers specified by the application while bypassing guest-side TCP/IP processing. 

On the host, \vsocknet{} forwards payloads between the guest vsock socket and the host network stack. Each guest vsock socket communicates with a host vsock socket over a vsock connection, and a host-side manager tool associates the host vsock socket with a corresponding host TCP socket. This socket-level indirection allows external peers to communicate with the CVM using standard TCP/IP. Inbound payloads arrive at the host TCP socket and are forwarded through the host vsock socket to the CVM. Outbound payloads traverse the same path in reverse.

\vsocknet{} uses sockmap to redirect traffic from a vsock socket to its corresponding TCP socket on the host (see \autoref{sec:proxy:sockmap}). Because sockmap requires prior registration of socket pairs, \vsocknet{} provides a manager tool to register them. When launching a CVM with QEMU, the administrator invokes the manager tool with the CVM's unique CID and a list of port mappings. During initialization, the manager tool uses the eBPF system call interface of the host Linux kernel to create a sockhash, a hash-table-based variant of sockmap~\cite{bpf-map-sockhash}, and attaches an eBPF-based verdict program to it before registering any socket pairs.

\begin{figure}[tb]
    \centering
    \includegraphics[width=\columnwidth]{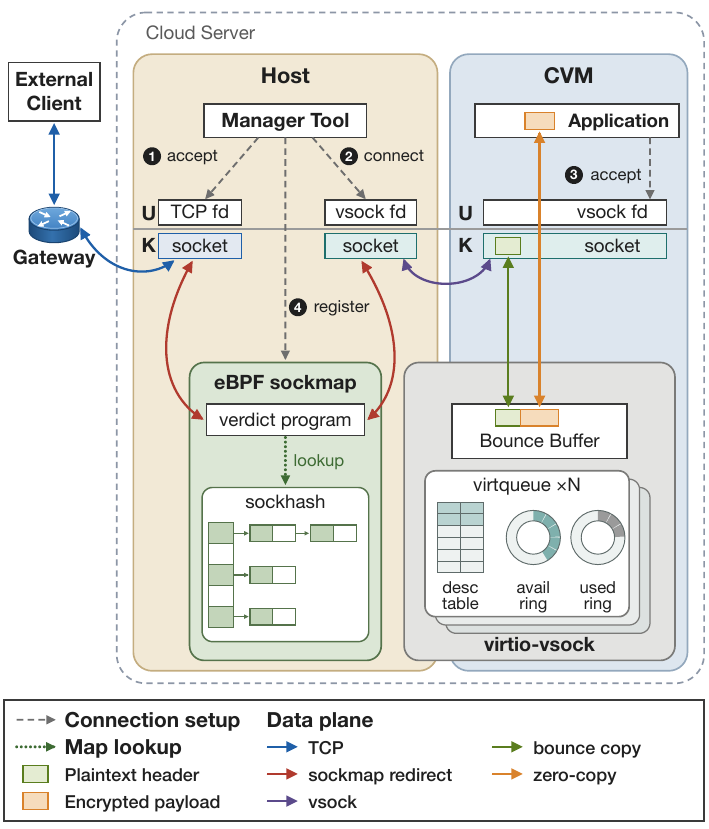}
    \caption{\vsocknet{} architecture.}
    \label{fig:vsocknet-arch}
\end{figure}

\autoref{fig:vsocknet-arch} shows an example in which a CVM runs a server application. The manager tool creates a listening TCP socket on the host port specified in each mapping supplied at CVM launch. The manager tool maintains a \textit{port mapping table} that associates each host listening socket with its corresponding guest vsock tuple, \texttt{(Guest CID, Guest port)}. After creating the listening sockets, the manager tool waits for incoming connections. When using \vsocknet{}, a guest application follows the standard socket programming paradigm: it obtains a socket descriptor using \texttt{socket()}, binds the socket to its service port, invokes \texttt{listen()}, and blocks in \texttt{accept()} until a connection request arrives. In the guest kernel, \vsocknet{} applies \texttt{bind()} and \texttt{listen()} to the underlying guest vsock socket, establishing a listener on the vsock port with the same number as the application's service port.

When an external client connects to a host TCP listener, the manager tool (1) accepts the connection to obtain a connected host TCP socket and retrieves the guest vsock tuple associated with that listener from the port mapping table. The manager tool then (2) connects a host vsock socket to the corresponding guest vsock listener. Upon receiving the connection request, the guest kernel creates a connected guest vsock socket, places it in the accept queue, acknowledges the connection to the host, and wakes the guest application. The guest server then (3) obtains a new descriptor for the connected guest vsock socket through \texttt{accept()}. Once the guest kernel's acknowledgment arrives and the host-side \texttt{connect()} call returns, the manager tool (4) registers both the connected host TCP socket and the connected host vsock socket in the sockhash.

When the guest acts as a client, each port mapping associates a host vsock port with an external server. At startup, the manager tool creates a host vsock listener on each mapped port. When the guest application invokes \texttt{connect()} with an external server, \vsocknet{} first connects a guest vsock socket to the host vsock listener whose port number matches the server's destination port. The manager tool accepts the connection to obtain a connected host vsock socket, establishes a host TCP connection to the corresponding external server, and registers both connected sockets in the sockhash.

The verdict program uses an eBPF sockmap redirection helper to forward traffic between the two sockets in each pair. Once the program is attached to the sockhash, the host kernel invokes it whenever a socket buffer (skb) arrives at the ingress of a socket registered in the sockhash. On the TX path, the program redirects each skb carrying a guest payload from the ingress of the host vsock socket to the egress of the host TCP socket. The host TCP/IP stack then transmits the payload to the external peer. On the RX path, the program redirects each skb from the ingress of the host TCP socket to the egress of the host vsock socket, which forwards the payload to the guest vsock socket via the virtio-vsock device.

\section{Optimizing Network Delegation Architecture}
\label{sec:design:opt}
State-of-the-art virtio-vsock-based network delegation architectures~\cite{graminetdx24ccs,libkrun} incur significant performance overhead, limiting their viability for hosting production cloud workloads. In this section, we discuss the performance bottlenecks and the optimizations that \vsocknet{} introduces to address them.

\subsection{Userspace Relay Inefficiency}
\label{sec:proxy:sockmap}

Both Gramine-TDX~\cite{graminetdx24ccs} and libkrun~\cite{libkrun} relay guest traffic through a host userspace component: Gramine-TDX uses socat~\cite{socat}, and libkrun uses its userspace VMM~\cite{libkrun-vmm}. As a result, each forwarded payload crosses the user–kernel boundary additional times and is copied through an intermediate userspace buffer before re-entering the kernel via system calls, incurring substantial performance degradation due to context switches and memory copying.

\noindent\textbf{Our Solution.}
\vsocknet{} keeps the host side of the data path entirely in the kernel by combining vhost-vsock with sockmap. The vhost-vsock backend runs in the host kernel and forwards guest I/O payloads between the guest vsock socket and the host vsock socket through virtio-vsock, without involving a userspace relay program or a VMM. Because these payloads arrive at a kernel socket, \vsocknet{} can use sockmap (\autoref{sec:bg:forwarding}) to redirect them between the host vsock socket and its paired host TCP socket. This design eliminates the context-switching and data-copying overhead of a userspace relay.

\subsection{Memory Copying Overhead}
\label{sec:design:zerocopy}
\noindent\textbf{Memory Copying in the virtio-vsock Front-End Driver.}
For a guest Linux CVM on SEV-SNP that uses paravirtualized I/O, payloads are copied between the userspace buffer and the in-kernel private buffer, then between the private buffer and the bounce buffer managed by SWIOTLB. The extra memory copying for bounce buffering in the data path causes a performance bottleneck inherent in the network delegation architecture, which relies on a paravirtualized virtio-vsock device.

\noindent\textbf{Our Solution.} 
\vsocknet{} adopts a zero-copy design that removes the extra payload copy introduced by bounce buffering. We adapt Linux to allocate virtio-vsock payload buffers via SWIOTLB directly from the shared bounce buffer, so that payloads move between userspace memory and the bounce buffer in a single copy, without passing through an in-kernel private buffer. On the TX path, \vsocknet{} copies encrypted I/O payloads directly from userspace into the shared bounce buffer for the virtio-vsock backend to read; on the RX path, it copies payloads directly from the shared bounce buffer to guest userspace. To enforce OTTR, we keep the plaintext protocol headers used by virtio-vsock in the original bounce-buffering path.

\subsection{Architectural Limitations of virtio-vsock}
\label{sec:design:vsock-refinements}

Virtio-vsock was originally designed to provide a communication channel between guest VMs and hypervisor services, independent of the VM's network configuration~\cite{virtio-vsock}. Given the intended use case, virtio-vsock is designed to handle low-bandwidth control traffic; it cannot meet the high-bandwidth, low-latency network data demands of modern cloud workloads. To address these limitations and repurpose virtio-vsock as a high-performance data-path transport, an essential design goal for \vsocknet{} is to optimize virtio-vsock as follows to tackle two main issues: (1) the \textbf{lack of receive offloading} and (2) the \textbf{single-queue constraint}. 

\subsubsection{Lack of Receive Offloading.}
The virtio-vsock device incurs significant throughput overhead compared to standard virtio-net because it lacks receive-path offloading, which batches received payloads to reduce interrupt notification and context-switching overhead. In KVM's mainline implementation, the virtio-vsock backend now processes each incoming packet by copying it into a guest-posted RX buffer, placing the buffer on the virtqueue, and notifying the guest with a virtual interrupt.

Although the virtio-vsock design reduces latency for guest-host communication, it handles bursty network workloads inefficiently. Unlike the virtio-net backend, virtio-vsock does not batch incoming packets sent to the virtio-vsock device. The backend sends a virtual interrupt to notify the guest front-end driver of each packet sent, significantly interrupting guest execution. Furthermore, each packet consumes a descriptor entry in the virtio-vsock device's available ring, which provides only a finite number of slots. Consequently, in the RX path, a burst of traffic can exhaust virtio-vsock's virtqueue entries, necessitating synchronous blocking, which waits in the backend until the guest processes and releases descriptors, incurring considerable performance overhead. %

\noindent\textbf{Our Solution.} We optimize the virtio-vsock backend by adopting the Generic Receive Offload~\cite{segmentation-offloads} (GRO) approach, coalescing small packets from the same data stream into a single large packet before delivery to the guest, enhancing throughput. 
\vsocknet{} incorporates the following changes. %
First, \vsocknet{} increases the guest's RX payload buffer size from 4\,KiB to 64\,KiB. This mirrors the configuration of Linux GRO, which can merge multiple incoming packets into a single coalesced packet of up to 64\,KiB in size before they enter the network stack. 
When the backend dequeues a guest-posted buffer in the RX path, it scans %
the available ring to identify a new flow, then packs those packets whose header fields (source CID, destination CID, source port, destination port, socket type, and payload-carrying opcode) match those of the first packet in the same flow.
The backend then constructs an updated packet header for the coalesced batch, places the descriptor in the RX virtqueue's used ring, and then makes a single notification to the guest. %
Extending the virtio-vsock device to batch packet processing in the RX path reduces virtual interrupts and virtqueue descriptor consumption, addressing the bottleneck the original design otherwise incurs.

\subsubsection{Single-Queue Constraint.}
The current virtio-vsock implementation in Linux provides a single RX/TX virtqueue pair.
This design poses a scalability bottleneck for \vsocknet{} when processing large and concurrent workloads, as using a single virtqueue pair cannot scale to multiprocessor execution, constraining parallel processing. The virtio-vsock's RX virtqueue is associated with one virtual interrupt line. %
Consequently, the RX processing is serialized on a single vCPU rather than being distributed across multiple vCPUs simultaneously.  On the TX path, packets generated by different guest cores are all enqueued into the same TX virtqueue, leading to lock contention and serialization.
On the host side, the backend serves the virtio-vsock device with a single worker thread, which similarly serializes packet processing.

\noindent\textbf{Our Solution.} \vsocknet{} addresses the scalability bottlenecks by extending virtio-vsock to support multiple RX/TX virtqueue pairs. We extend the userspace VMM to expose multiple virtqueue pairs through the virtio-vsock device's configuration space at initialization. We also extend the virtio-vsock front-end driver and the virtio-vsock backend on Linux to support multiple pairs. The front-end driver accesses the configuration space during probe via the virtio-PCI control plane and initializes the corresponding virtqueues. As a standard virtio device, each of the virtqueues has its own TX and RX rings and an associated virtual interrupt vector. %

We extend the virtio-vsock backend to assign a worker thread to each virtqueue pair, enabling parallel processing of workloads assigned to different virtqueues.
\vsocknet{} assigns packets to virtqueue pairs by hashing the connection tuple and taking the hash modulo the number of queues. Packets from the same connection, therefore, map to the same queue, preserving in-order delivery within a flow, whereas packets from different connections can be distributed across queues.
This multi-queue architecture eliminates the serialization bottlenecks associated with a single-queue design. On the RX side, different RX virtqueues map to distinct virtual interrupts, scaling interrupt processing across multiple vCPUs. On the TX side, packets produced by different vCPUs can be directed to different TX virtqueues rather than contending for a single shared path. %

\subsubsection{Optimizing the virtio-vsock Front-End Driver.}
The current virtio-vsock front-end driver in Linux is not architected for high-throughput operation. Processing concurrent connection flows incurs substantial lock contention, significantly degrading scalability. \vsocknet{} removes these bottlenecks with two targeted changes.

\noindent\textbf{Unreclaimed TX Virtqueue Descriptors.}
The first performance bottleneck occurs within the TX path. When the front-end driver initiates a packet transmission, it enqueues a descriptor in the TX virtqueue for the backend to consume. Upon processing the buffer, the host attaches a new descriptor to the used ring and issues a notification to the guest. In response, the guest schedules the worker thread to release the consumed memory buffers and reclaim descriptor slots in the available and used rings. Under bursty workloads, scheduling latency for this worker can cause an exhaustion of ring slots, as attached ring descriptors remain unreclaimed. This pressure is compounded by synchronization overhead: the worker thread must acquire the TX virtqueue's associated lock before proceeding with its work. This results in lock contention with the driver's TX path sender, as it also needs to acquire the same lock to update the TX available ring and attach the TX payloads. The dual-sided effect prolongs the TX path processing, as the driver cannot acquire free slots to attach virtio-vsock descriptors to the available ring, therefore throttling the overall network throughput.

\noindent\textbf{Our Solution.}
\vsocknet{} removes lock contention by reclaiming completed TX descriptors during the front-end driver's TX path, rather than deferring reclamation to the completion worker. Whenever the front-end driver acquires the TX spinlock to submit a new packet, it iterates both the available and used rings of the TX virtqueue to reclaim descriptors already consumed by the host, then places the new descriptor on the available ring as intended.
Because reclamation now runs as part of the TX path, suppose the worker is later scheduled; it finds no remaining used-ring entries to reclaim and quickly releases the lock without contending with subsequent senders. This pattern mirrors the NAPI~\cite{linux-napi}-mode TX path in virtio-net, which similarly folds completion reclamation into the TX path to sustain bursty throughput.

\noindent\textbf{Lock Contention in vsock Connection Lookup.}
We also observed lock contention during lookups in the vsock connection table, which the guest Linux maintains as an array of buckets, each a doubly linked list of connection entries. %
Linux uses a single global spinlock to protect every lookup and insertion, and the bucket index is computed by hashing the \texttt{(Host CID, Guest port)} pair.

Network applications typically listen on a single port and use that port to serve multiple external clients concurrently. As described above, \vsocknet{} preserves this behavior by establishing one guest--host vsock connection for each external TCP flow. For each TCP connection directed to a given IP address and guest port, the manager tool creates a corresponding vsock connection bound to the same guest port. The connection table uses the \texttt{(Host CID, Guest port)} pair as its hash key. Consequently, concurrent vsock connections with the same host CID and guest port are assigned to the same bucket. A lookup traverses the bucket's linked list sequentially, comparing the lookup key with successive entries until it finds a match. Thus, worst-case lookup cost grows linearly with the number of connections in the bucket.

\noindent\textbf{Our Solution.}
\vsocknet{} enlarges the connection table and adapts the hash key to include the \texttt{Host port}, distinguishing connections that previously collided in the same bucket and allowing the new hash to spread them across buckets.

\section{Evaluation}
\label{sec:evaluation}

\subsection{Implementation}
\label{sec:implementation}

We prototype \vsocknet{} for CVMs hosted on AMD SEV-SNP using AMD's open-source SEV-SNP software stack~\cite{amdsev}. The stack includes the host kernel, guest kernel, and QEMU for launching SEV-SNP-protected CVMs. %
On the host, we added 509 LoC to Linux 6.11-rc3, of which 352 LoC implement multi-queue support and receive offloading in vhost-vsock, and 157 LoC enable zero-copy redirection in sockmap and the virtio-vsock transport.
On the guest, we added 649 LoC to Linux 6.13. The changes include 326 LoC
for multi-queue support in the virtio-vsock front-end driver, 146 LoC for
intercepting TCP socket creation and substituting the underlying
transport with virtio-vsock, 118 LoC for allocating payload memory
directly from the SWIOTLB bounce-buffer region for zero-copy, and 59 LoC for
optimizing the virtio-vsock front-end driver.
We added 157 LoC on top of QEMU v9.1.0 to support multi-queue in virtio-vsock. Finally, the manager tool and the verdict program comprise 344 LoC in total for initializing and redirecting network traffic in the host kernel. 

\subsection{Experimental Setup}
\label{sec:eval:setup}

We tested SEV-SNP CVMs on a Dell PowerEdge R7515 server with one 32-core AMD EPYC 7543P CPU at 2.8\,GHz (64 SMT threads in total) and 128\,GiB DRAM. The server is connected to a separate client machine through a single Intel 40\,Gbps NIC driven by the \texttt{i40e} driver. We disable CPU frequency boost features to lessen performance data fluctuation. The host kernel, guest kernel, and QEMU vary across the variants we evaluate, but all build on AMD's open-source SEV-SNP software stack~\cite{amdsev}. We tested Linux SEV-SNP CVMs assigned with 8 vCPUs and 8\,GiB of memory. All CVMs use bounce buffers, enforced by the \texttt{swiotlb=force} kernel parameter.

We compare four software configurations, summarized in \autoref{tab:variants}. \textbf{\emph{Bare metal}} runs the workload directly on the host Linux without virtualization, providing a non-CVM performance ceiling. We limit the bare-metal instance to 8 CPUs and 8\,GiB of memory to match the CVM resource budget. We tested three SEV-SNP CVM configurations. \textbf{\emph{Virtio-net}} uses the default Linux TCP/IP stack over a virtio-net device with 8 RX/TX virtqueue pairs and GRO, representing the conventional CVM networking model. 
\textbf{\emph{Libkrun}}~\cite{libkrun} runs the guest in the libkrun VMM~\cite{libkrun-vmm} with TSI network delegation~\cite{libkrun-tsi}. We assign the libkrun CVM the same 8 vCPUs and 8\,GiB of memory and run it on the same host kernel as others. We do not evaluate Gramine-TDX because it targets Intel TDX and does not support SEV-SNP, focusing on comparing CVMs running Linux guests.
\textbf{\emph{\vsocknet{}}} runs the \vsocknet{} prototype. This profile includes all optimizations (see \autoref{sec:design:vsock-refinements}), incorporating 8 RX/TX virtqueue pairs that match the virtio-net configuration. %
For virtio-net and \vsocknet{}, the host data plane is managed by the corresponding vhost backend (vhost-net for \emph{virtio-net} and vhost-vsock for \vsocknet{}). In contrast, we use the userspace virtio-vsock device that libkrun's VMM implements.

\begin{table}[tb]
\centering
\small
\caption{Benchmarking variants.}
\label{tab:variants}
\setlength{\tabcolsep}{4pt}
\begin{tabular}{ll}
\toprule
\textbf{Variant} & \textbf{Execution environment} \\
\midrule
Bare metal   & Bare-metal Linux instance \\
Virtio-net   & CVM with virtio-net \\
Libkrun      & CVM with libkrun virtio-vsock + TSI VMM relay~\cite{libkrun-vmm} \\
\vsocknet{}  & CVM with optimized virtio-vsock + sockmap \\
\bottomrule
\end{tabular}
\end{table}

\subsection{Network Latency and Throughput}
\label{sec:eval:network-microbench}

We evaluate netperf~\cite{netperf} in \texttt{TCP\_RR} mode to quantify the round-trip latency of a client sending a 1-byte payload to a server within the CVM and receiving a 1-byte response.
We also measure TCP throughput with iperf3~\cite{iperf}. iperf3 drives 8
concurrent streams, matching the number of guest vCPUs. We run iperf3 in
both directions: the default direction measures CVM RX, and reverse mode
(\texttt{-R}) measures CVM TX. Each iperf3 run uses a 5-second
measurement window after a 5-second warm-up. We report the mean of 10
iperf3 runs and 15 3-second netperf runs.

\begin{figure*}[tb]
  \centering
  \includegraphics[width=\textwidth]{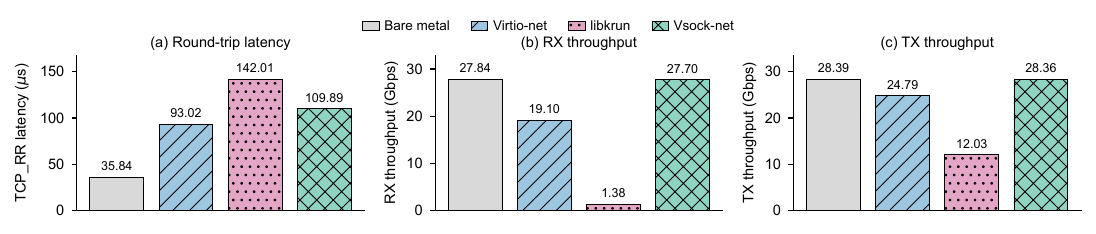}
  \caption{Network latency and throughput. (a) Round-trip latency. (b) RX throughput. (c) TX throughput.}
  \label{fig:network-microbench}
\end{figure*}

\noindent\textbf{Latency.}
\autoref{fig:network-microbench}a shows the performance of \texttt{TCP\_RR}. %
Libkrun performs worse than virtio-net, resulting in a $1.53\times$ higher latency.
The latency overhead stems from compounded factors, including context switching and memory-copying costs due to the libkrun userspace relay, bounce-buffer copies, and the per-packet work of the libkrun userspace virtio-vsock device. \vsocknet{} addresses these bottlenecks with sockmap's kernel-space forwarding, zero-copy, and virtio-vsock optimizations, achieving much shorter latency.

The resulting latency of \vsocknet{} remains $18.14\%$ higher than that of virtio-net. Sockmap leverages the Linux workqueue mechanism to perform packet forwarding asynchronously. Specifically, sockmap submits forwarding operations as work items to a designated workqueue. Later, for each work item, the kernel schedules a worker thread to process it, which then executes the corresponding forwarding request. For the TCP round-trip operation in \texttt{TCP\_RR}, sockmap submits two forwarding requests to the workqueue: one for CVM-to-host, and the other for host-to-CVM. The scheduling artifacts involved in sockmap's socket forwarding process lead to higher latency in \vsocknet{} than in virtio-net, which employs a hybrid event-driven and polling approach, resulting in lower latency.%

\noindent\textbf{Throughput.}
\autoref{fig:network-microbench}b and \autoref{fig:network-microbench}c show that %
\vsocknet{} substantially outperforms libkrun, achieving a $20.07\times$ higher throughput on RX and a $2.36\times$ higher throughput on TX. Combined with the multi-queue design, receive offloading in vhost-vsock improves RX throughput by sending coalesced packets in batches to amortize frequent notification overhead. On the other hand, \vsocknet{} outperforms virtio-net due to the removal of the complex guest TCP/IP stack with virtio-vsock and the zero-copy design, resulting in a throughput improvement by $45.03\%$ on RX and $14.40\%$ on TX.

\subsection{Ablation Study}
\label{sec:eval:ablation}
To evaluate the efficacy of each optimization in \vsocknet{}, we conduct an ablation study that applies the optimizations listed in \autoref{tab:ablation} cumulatively over the Vanilla configuration in the top-down order. We measure the throughput of each ablation configuration using iperf3 with 8 parallel streams, repeating the test 10 times. %

\begin{figure}[tb]
  \centering
  \includegraphics[width=\columnwidth]{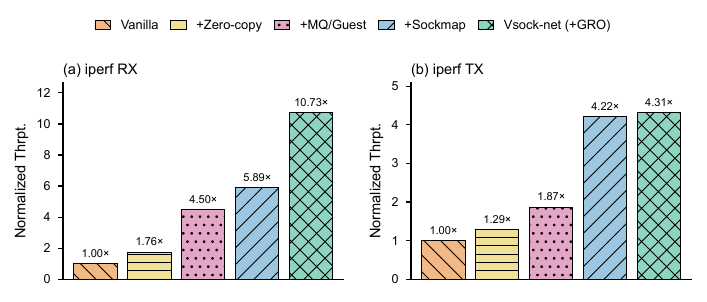}
  \caption{Ablation study. (a) RX throughput. (b) TX throughput. Throughput is normalized to Vanilla.}
  \label{fig:ablation}
\end{figure}

\autoref{fig:ablation} presents the RX and TX throughput results of the ablation study, with each configuration's throughput normalized to Vanilla. \textbf{+Zero-copy} eliminates bounce-buffer copies, improving RX throughput by $75.69\%$ and TX throughput by $29.46\%$. \textbf{+MQ/Guest} builds on +Zero-copy and improves RX throughput to $4.50\times$ and TX throughput to $1.87\times$ compared to Vanilla, due to multi-queue support and reduced lock contention, which enables parallel processing.
\textbf{+Sockmap} further enhances the RX and TX throughput with the kernel-space sockmap forwarding that replaces socat. %
\textbf{+GRO} optimizes the virtio-vsock backend on top of all the preceding optimizations, further improving RX throughput by $1.82\times$ over +Sockmap.

\begin{table}[tb]
\centering
\small
\caption{Ablation configurations.}
\label{tab:ablation}
\setlength{\tabcolsep}{4pt}
\begin{tabular}{lll}
\toprule
\textbf{Configuration} & \textbf{Description} & \textbf{Design} \\
\midrule
Vanilla     & mainline virtio-vsock + socat relay            & --- \\
+Zero-copy  & zero-copy data path                      & \autoref{sec:design:zerocopy} \\
+MQ/Guest   & multi-queue + front-end optimization    & \autoref{sec:design:vsock-refinements} \\
+Sockmap    & in-kernel eBPF sockmap forwarding                   & \autoref{sec:proxy:sockmap} \\
+GRO        & receive offloading in vhost-vsock        & \autoref{sec:design:vsock-refinements} \\
\bottomrule
\end{tabular}
\end{table}

\subsection{Application Benchmarks}
\label{sec:eval:app}

\begin{table}[h]
    \footnotesize
    \centering
    \caption{Application benchmarks.}
    \label{table:appbenchmark_desc}
    \begin{tabular}{|l|p{6.2cm}|}
        \hline
        \textbf{Name}  & \textbf{Description} \\ \hline
        Redis & Redis v6.2.6~\cite{redis} serving requests through a single-threaded event loop, tested against a remote client running redis-benchmark~\cite{redis-benchmark} with default settings, using 50 parallel connections sharing 100K total requests. \\ \hline
        Memcached & A multi-threaded Memcached v1.6.14~\cite{memcached} server serving requests from a client running memtier\_benchmark~\cite{memtier-benchmark}, with 2 threads, 25 connections per thread, 32-byte values, and separate 10-second GET and SET runs. \\ \hline
        Nginx & Nginx v1.25.2~\cite{nginx} server that handles requests from a wrk~\cite{wrk} client using 8 threads, 100 connections, and a 10-second test that fetches a 13.5\,KiB page containing 10\,KiB of base64-encoded random data. %
        The benchmark covers both plain HTTP and HTTPS configurations; for HTTPS, we use the stock OpenSSL 3.0.2 integrated with Nginx, with a self-signed ECDSA-P256 certificate and TLS 1.3 with AES-128-GCM cipher.\\ \hline
    \end{tabular}
\end{table}

\begin{figure*}[tb]
  \centering
  \includegraphics[width=\textwidth]{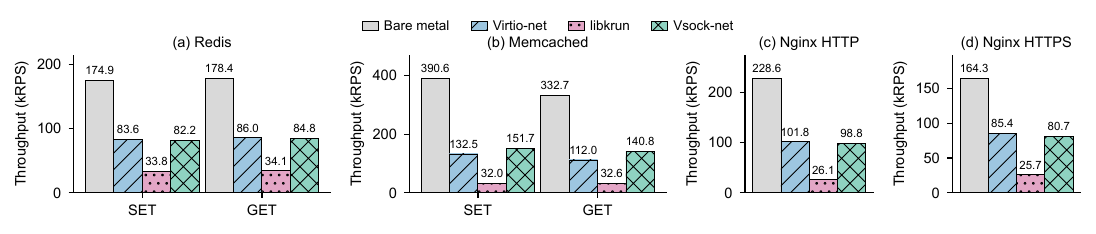}
  \caption{Application benchmark throughput for (a) Redis. (b) Memcached. (c) Nginx under HTTP. (d) Nginx under HTTPS.}
  \label{fig:app-bench}
\end{figure*}

We also tested application benchmarks with the configuration listed in \autoref{table:appbenchmark_desc}. We repeated each measurement 5 times and report the mean throughput in k-Requests-per-second (kRPS) for each operation (see \autoref{fig:app-bench}) along with the operation latencies for Redis and Memcached in \autoref{tab:app-latency}.

\noindent\textbf{Redis.}
\autoref{fig:app-bench}a and \autoref{tab:app-latency} both show that \vsocknet{} significantly outperforms libkrun in throughput and latency. Compared to virtio-net, \autoref{fig:app-bench}a shows that \vsocknet{} matches the performance of virtio-net.
\autoref{tab:app-latency} shows that \vsocknet{} outperforms virtio-net in p50 latency while exhibiting modest overhead in the p99 latency; this is due to the scheduling delays caused by the workqueue mechanism used by sockmap to forward socket workloads on the host.

\noindent\textbf{Memcached.}
\autoref{fig:app-bench}b shows that \vsocknet{} performs substantially better than libkrun in Memcached; \vsocknet{} outperforms virtio-net by $14.49\%$ and $25.71\%$, in SET and GET operations, respectively. Compared to Redis, Memcached's multi-threaded server processes multiple requests in parallel and better exploits the scalability gains of \vsocknet{}'s multi-queue transport. \autoref{tab:app-latency} shows a similar trend. \vsocknet{} achieves an $8.82\%$ and $17.5\%$ shorter p50 latency on SET and GET than virtio-net. However, the advantages disappear at p99 latency, where \vsocknet{} incurs greater scheduling delays, similar to Redis.

\begin{table}[tb]
\centering
\footnotesize
\caption{Redis and Memcached (Mcd) latency (ms).}
\label{tab:app-latency}
\setlength{\tabcolsep}{3pt}
\renewcommand{\arraystretch}{0.95}
\begin{tabularx}{\linewidth}{Xrrrr}
\toprule
 & \textbf{Bare metal} & \textbf{Virtio-net} & \textbf{Libkrun} & \textbf{\vsocknet{}} \\
\midrule
Redis SET p50  & 0.27 & 0.59 & 1.35 & 0.51 \\
Redis SET p99  & 0.40 & 0.95 & 3.42 & 1.06 \\
Redis GET p50  & 0.26 & 0.57 & 1.34 & 0.46 \\
Redis GET p99  & 0.39 & 0.92 & 3.16 & 0.99 \\
Mcd SET p50  & 0.12 & 0.34 & 1.53 & 0.31 \\
Mcd SET p99  & 0.30 & 0.72 & 1.87 & 0.78 \\
Mcd GET p50  & 0.14 & 0.40 & 1.50 & 0.33 \\
Mcd GET p99  & 0.37 & 0.92 & 1.85 & 0.90 \\
\bottomrule
\end{tabularx}
\end{table}

\noindent\textbf{Nginx.}
\autoref{fig:app-bench}c and \autoref{fig:app-bench}d report Nginx's throughput under both HTTP and HTTPS. %
Under HTTP, Nginx's multi-process worker model leverages \vsocknet{}'s multi-queue virtio-vsock transport to serve requests in parallel. \vsocknet{} outperforms libkrun by $3.79\times$ and achieves throughput comparable to virtio-net. Under HTTPS, encryption incurs substantial CPU overhead in Nginx, reducing overall throughput. %
\vsocknet{} outperforms libkrun by $3.14\times$, despite remaining slightly slower than virtio-net. Our analysis indicates that this gap is attributable to increased CPU utilization, which induces scheduling delays in the sockmap subsystem.

\subsection{Multi-CVM Workloads}
\label{sec:eval:multi-vm}
\begin{figure*}[tb]
  \centering
  \includegraphics[width=\textwidth]{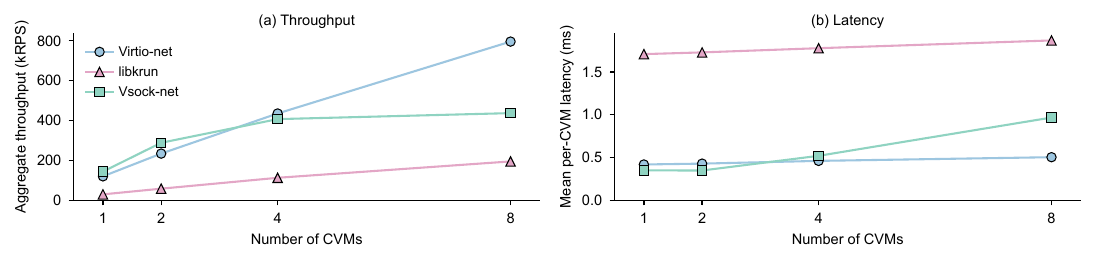}
  \caption{Multi-CVM scalability of Memcached. (a) Aggregate throughput across all CVMs. (b) Mean per-CVM latency.}
  \label{fig:multi-vm}
\end{figure*}

To evaluate \vsocknet{}'s scalability when multiple CVMs concurrently execute, we run the Memcached workload as configured in \autoref{sec:eval:app} with 1, 2, 4, and 8 co-located SEV-SNP CVMs on the same host. We report aggregate throughput and the mean per-CVM latency. Each CVM uses the same configuration as in the single-CVM experiment, and the client machine runs one independent memtier\_benchmark instance per CVM concurrently.

\autoref{fig:multi-vm}a and \autoref{fig:multi-vm}b present the aggregate throughput across all CVMs and the mean per-CVM latency, respectively. As the number of CVMs scales, virtio-net demonstrates the best overall scalability, achieving steady throughput gains and maintaining low latency up to 8 CVMs. In contrast, \vsocknet{} shows a clear performance inflection point; while it leads both virtio-net and libkrun in throughput and latency at lower CVM counts (1 and 2), its throughput flattens, and its latency increases sharply when hosting 8 CVMs. Libkrun performs the worst at every CVM count.

\vsocknet{}'s performance regression at 8\,CVMs is caused by eBPF sockmap redirection under high CPU pressure. For each packet redirection, the verdict program does not complete transmission to the peer socket synchronously. Instead, it enqueues a workqueue item that a worker later consumes, which invokes \texttt{skb\_send\_sock()} on the peer socket. We use bpftrace~\cite{bpftrace} to attach kprobes~\cite{kprobes} at the workqueue enqueue and execution points and measure the latency between item enqueue and worker execution on a CPU. The median latency falls in the $[8,16)\,\mu$s bucket. However, $23\%$ of workqueue items wait longer than 64\,$\mu$s and $9\%$ wait longer than 256\,$\mu$s, with the maximum extending to 4096\,$\mu$s. Each end-to-end Memcached request traverses this scheduling step twice, once in each direction, so this latency directly inflates request latency. The long tail of the workqueue scheduling-delay distribution shows that, when host CPU resources become constrained, eBPF sockmap redirection may be delayed by workqueue scheduling. This limitation could be addressed by incorporating a hybrid-polling approach, like virtio-net. We leave the optimization as future work.

\subsection{Virtio-vsock Transport Latency and Throughput}
\label{sec:eval:vsock}

The optimizations incorporated by \vsocknet{} accelerate communication between host and guest VMs built on virtio-vsock. To quantify efficacy, we compare the performance of mainline virtio-vsock in Linux with that of the virtio-vsock optimizations that we introduced for \vsocknet{}. %
For latency evaluation, we develop a custom client that performs a simple request-response exchange with the server for a 1-byte payload and records the per-iteration round-trip latency over 50,000 iterations, after 2,000 warm-up iterations, across 5 rounds. For throughput, we test iperf-vsock~\cite{iperf-vsock} with its default settings over a 5-second measurement window after a 5-second warm-up, repeating the test 10 times. We run iperf-vsock in both directions to capture host-to-guest and guest-to-host throughput. To evaluate the effect of \vsocknet{}'s multi-queue extension, we run iperf-vsock with two configurations: a single client and 8 parallel clients, connecting each to a server port (8 in total). %

\begin{figure*}[tb]
  \centering
  \includegraphics[width=\textwidth]{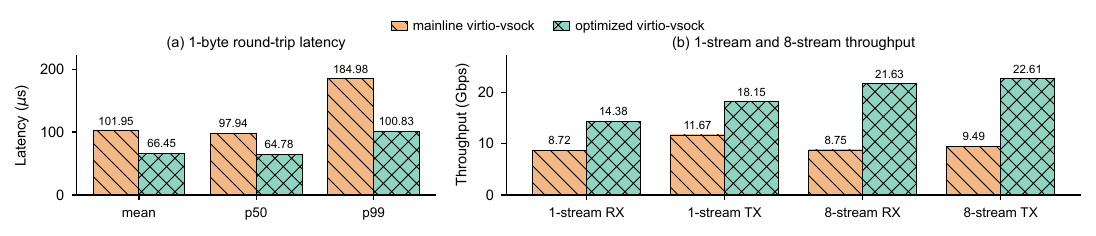}
  \caption{Virtio-vsock transport microbenchmarks. (a) 1-byte round-trip latency (mean, p50, p99). (b) Throughput on 1-stream and 8-stream configurations.}
  \label{fig:vsock-microbench}
\end{figure*}
\autoref{fig:vsock-microbench}a shows that the mean and p50 1-byte round-trip latency of optimized virtio-vsock is roughly $34\%$ lower than mainline virtio-vsock, whereas the p99 latency improvement becomes bigger; optimized virtio-vsock reaches a $45.49\%$ reduction in latency.
\autoref{fig:vsock-microbench}b shows 1-stream and 8-stream throughput side by side. On a single client process, optimized virtio-vsock significantly improves over mainline virtio-vsock, reaching $64.91\%$ and $55.53\%$ performance gains in RX and TX, respectively. With 8 parallel client processes, mainline virtio-vsock's throughput does not scale in either direction because its single-queue virtio-vsock transport serializes all flows through a single TX and RX queue, whereas optimized virtio-vsock's 8 virtqueue pairs enable parallel processing across vCPUs. Optimized virtio-vsock achieves a $2.47\times$ and $2.38\times$ higher throughput than mainline virtio-vsock.

\subsection{Security Analysis}
\label{sec:eval:security}

\noindent\textbf{OTTR Enforcement.} On the RX path, the guest kernel copies each virtio-vsock header from shared memory into private memory exactly once, before any access. Because the kernel is built without a TCP/IP stack, \vsocknet{} is not vulnerable to the TOCTTOU attack (\autoref{sec:motivating:example}) that we identified in a prior virtio-net-based system~\cite{bifrost23atc}, whose guest reads the header multiple times from shared memory that the host controls.

\noindent\textbf{Network Stack Vulnerabilities.} \vsocknet{} removes the TCP/IP stack from the guest kernel; therefore, vulnerabilities in the TCP stack no longer affect CVMs. For example, CVE-2026-98432~\cite{cve202698432} is a use-after-free in IPv4 TCP connection establishment: a retransmitted SYN can use IP options that the kernel has already freed, allowing a remote attacker to execute code without authentication. Unlike virtio-net, \vsocknet{} excludes the affected code from the guest kernel. The same holds for vulnerabilities that internal attackers reach through system calls, such as CVE-2023-0461~\cite{cve20230461}, a use-after-free in the TCP upper-layer-protocol code that allows local privilege escalation.

\noindent\textbf{Risks of Delegation.} Paravirtualized networking relies on the host to mediate all network I/O of a CVM, with virtio-net as with \vsocknet{}. The two designs use different host components to carry guest traffic and thus expose different attack surfaces on the host. In either case, end-to-end encryption protects the confidentiality and integrity of network payloads, so a host that tampers with them can only compromise availability and performance. Network delegation additionally places TCP state in the host, resulting in side-channel leakage, which we consider out of scope (\autoref{sec:design:threat}). This information, however, does not weaken the protection that end-to-end encryption provides: protocols such as TLS assume an adversary that observes and controls the network, so their confidentiality and integrity guarantees do not depend on keeping TCP state secret. What the host gains is a more direct view of information that it could largely infer from the packets themselves: with virtio-net, TCP headers already expose the advertised window and the options negotiated at connection setup, and both the congestion window and the congestion control algorithm can be inferred from the network path, by passive observation~\cite{jaiswal04infocom} or by perturbing the connection~\cite{mishra20sigmetrics}. %
Finally, \vsocknet{} hooks guest system calls to direct connections to/from localhost to a vsock socket with a localhost CID (\texttt{VMADDR\_CID\_LOCAL}), avoiding pass-through to the host.

\noindent\textbf{Limitations.} Our threat model assumes that the components \vsocknet{} relies on are correct. This assumption is easier to defend for about 5K LoC than for a TCP/IP stack of more than 80K LoC, but it is not guaranteed: CVE-2024-50264~\cite{cve202450264}, for example, is a use-after-free in the virtio-vsock transport. In addition, removing the TCP/IP stack removes netfilter, and \vsocknet{} does not yet offer tenants a way to restrict which guest ports accept connections; adding a port allowlist at the guest vsock socket layer is future work.

\section{Discussion}

\noindent\textbf{kTLS.} Although our current \vsocknet{} prototype integrates with userspace TLS libraries, the architecture is compatible with kTLS. %
kTLS acts as a socket-layer wrapper that encrypts data in the kernel before handing it down to the transport layer.  %
TLS requires only an ordered, continuous byte stream to accurately track data for encryption and decryption; it is entirely agnostic to how the underlying transport layer moves those bytes.
Crucially, kTLS operates independently of the TCP protocol. Therefore, it can be adapted to support \vsocknet{} by tracking stream offsets via the vsock socket's internal transmission counters. %

\noindent\textbf{VM Migration.} CVM migration is an ongoing research topic, and commodity hypervisors such as KVM still lack mainline support for migrating AMD SEV-SNP CVMs~\cite{li2024vhpc,yang24apsys,yang26tc,cpc2024atc}. Our \vsocknet{} prototype does not support CVM migration. Although KVM can transparently migrate virtio data structures in memory, migrating a CVM that uses \vsocknet{} poses additional challenges: the destination must instantiate the host-side relay, synchronize it with the source state, accommodate a potential CID change, and reestablish the forwarding channel to prevent connection resets. We leave this integration to future work. Conversely, network delegation over virtio-vsock is already a building block of CVM migration. Intel TDX relies on a Migration TD (MigTD)~\cite{migtd,tdx-migtd-guide}, a service CVM that evaluates the migration policy and transfers the migration session key to the destination platform; MigTD communicates over virtio-vsock and relies on the host to relay its traffic to the peer, for which its reference setup uses socat~\cite{migtd}. \vsocknet{}'s sockmap-based redirection (\autoref{sec:proxy:sockmap}) can replace socat in this setup with an in-kernel relay.

\noindent\textbf{Integrating an Optimized Host Network Stack.} The data path of \vsocknet{} currently goes through the host kernel's network stack, which introduces inherent latency due to its monolithic design. As a future performance optimization, like Bifrost~\cite{bifrost23atc}, we plan to adapt the current in-kernel forwarding scheme to a bypass architecture, such as mTCP~\cite{mtcp14nsdi} or a vhost-user~\cite{vhost-user} backend that uses the Data Plane Development Kit (DPDK), enabling further end-to-end performance gains for CVMs.

\noindent{\textbf{Portability.}} Although the current \vsocknet{} prototype only supports Linux guests on SEV-SNP, we believe that porting the implementation to other architectures, such as Arm CCA~\cite{cca} or Intel TDX~\cite{tdx}, will be seamless. \vsocknet{} builds on the virtio-vsock mechanism and a kernel-based socket-forwarding scheme, which imposes no architectural dependencies. We leave porting and evaluating \vsocknet{} on CVM systems as an alternative to SEV-SNP for future work. %
\vsocknet{} is compatible with systems that support virtio-vsock, including AWS Nitro Enclaves~\cite{aws-nitro-enclaves} and Gramine-TDX. For Gramine-TDX, \vsocknet{}'s optimizations to the virtio-vsock backend (multi-queue and GRO) can be reused directly; sockmap can replace socat to enhance performance. Gramine-TDX's front-end driver needs changes to support multi-queue and \vsocknet{}'s zero-copy optimization, and its socket-related system call handlers will need to be adapted to interface with the vsock socket integrated with \vsocknet{}'s sockmap-based forwarding.

\noindent\textbf{QUIC Support.} QUIC~\cite{rfc9001} is a userspace transport protocol built on UDP, with built-in TLS support. QUIC is compatible with \vsocknet{}: as with TCP+TLS, encrypted payloads are channeled end-to-end, and the encryption keys are sealed in guest-private memory. Supporting QUIC requires engineering effort to extend vsock and sockmap to handle \texttt{SOCK\_DGRAM} sockets in the UDP data path. We leave this as future work.

\section{Related Work}
\label{sec:related}

Past works~\cite{shard21usenix,hacksaw23ccs} reduce the attack surface of commodity OS kernels, such as Linux, by debloating the kernel TCB and removing unnecessary code. %
Alternatively, others~\cite{graminetdx24ccs,splitcont2025usenix} employ a clean-slate design to create a new OS with a small TCB for CVMs. These systems delegate complex features, such as file systems and networking, to the host. Wallet~\cite{wallet26nsdi} also reduces the TCB of CVMs: it runs applications on a library OS and leaves networking to an untrusted guest OS within the same CVM, which still runs a monolithic network stack over paravirtualized I/O. In contrast, \vsocknet{} reduces the TCB of a commodity Linux kernel required to support networking within CVMs. Split containers forward system calls to the host, exposing the guest to Iago attacks~\cite{iago13asplos} through the values the host returns. \vsocknet{} forwards no system calls; the guest completes each socket operation itself, and the host-supplied values that it interprets are limited to the fields of the virtio-vsock header. Like Gramine-TDX and libkrun~\cite{libkrun}, \vsocknet{} uses the paravirtualized virtio-vsock device to proxy network traffic between a CVM and its host; we identify key bottlenecks and optimize the network delegation architecture to achieve performance similar to the insecure virtio-net baseline for Linux-based CVMs.

Bifrost~\cite{bifrost23atc} secures and accelerates virtio-net I/O for CVMs with a userspace vhost-user backend, while keeping the full Linux network stack in the guest. It enforces OTTR on packet headers, removes a payload copy by letting kTLS operate on bounce-buffer memory, and reassembles TCP/IP packets at the backend. \vsocknet{} differs in three ways. First, its copy elimination does not depend on kTLS: it works with userspace TLS libraries, as in our prototype, and remains compatible with kTLS. Second, \vsocknet{} optimizes the virtio-vsock infrastructure itself, adding receive offloading and multi-queue support and optimizing the front-end driver, whereas Bifrost reassembles TCP/IP packets in its userspace backend. Third, and most importantly, \vsocknet{} reduces the guest TCB. Because Bifrost retains the guest network stack, enforcing OTTR requires auditing the entire stack, and our analysis identifies an OTTR violation in the Bifrost artifact (\autoref{sec:motivating:example}). In contrast, \vsocknet{} removes the TCP/IP stack from the guest and therefore achieves OTTR enforcement over the much smaller virtio-vsock codebase.

Others~\cite{227669,10143220,nakamuraacns18} enhance container network performance by bypassing the virtual overlay stack and virtual switch. They achieve this by passing host-created sockets directly into the container. However, this shared-kernel approach is intrinsically incompatible with CVMs: the host and guest do not share a namespace, and the host cannot access the CVM's private memory. %

NetKernel~\cite{254414} decouples the network stack from guest VMs into a single, shared Network Stack Module (NSM) operated by the cloud provider to improve infrastructure efficiency and support flexible deployment. NetKernel requires bespoke software infrastructure that uses a shared-memory communication mechanism to forward traffic between guest VMs and the NSM, which runs in a separate VM. Socket-outsourcing~\cite{hidekisac09} forwards network payloads at the socket layer from the guest kernel to the host. Both NetKernel and socket-outsourcing support legacy unprotected VMs and require unrestricted host access to VM memory—which is fundamentally incompatible with CVM architectures that enforce strict memory isolation and protection between CVMs and their host. Extending NetKernel to operate with CVMs could therefore require substantial engineering effort and a careful retrofit to preserve CVM security guarantees. In contrast, \vsocknet{} builds on Linux's existing virtio-vsock abstraction, which uses the standard virtio protocol and its built-in shared-memory infrastructure for secure network delegation, which is readily compatible with CVM deployments, offering better portability and maintainability. %

\section{Conclusion}

This paper presented \vsocknet{}, a paravirtualized network delegation architecture that removes the TCP/IP stack from the TCB of Linux-based CVMs. Vulnerabilities in the guest TCP/IP stack therefore no longer affect the CVM, including the TOCTTOU vulnerability that we identified in Bifrost. \vsocknet{} proxies guest network traffic to the host over an optimized virtio-vsock device and an in-kernel relay, so the smaller TCB does not cost performance: \vsocknet{} outperforms libkrun, a state-of-the-art network delegation architecture, as well as virtio-net with a full TCP/IP stack in the guest. Our virtio-vsock optimizations can also benefit systems built on virtio-vsock, such as Kata Containers and AWS Nitro Enclaves.

\bibliographystyle{ACM-Reference-Format}
\bibliography{sample-base}

\end{document}